\documentclass[letterpaper]{article} 
\usepackage{aaai2027}  
\usepackage[hyphens]{url}  
\usepackage{graphicx} 
\usepackage{natbib}  
\usepackage{caption} 
\usepackage{newfloat}
\usepackage{listings}
\usepackage{array}
\usepackage{tabularx}
\newcolumntype{Y}[1]{>{\centering\arraybackslash}m{#1}}
\usepackage{multirow}
\DeclareCaptionStyle{ruled}{labelfont=normalfont,labelsep=colon,strut=off} 
\usepackage{booktabs}

\title{Beyond Identifiability: A Multidimensional Dataset for Human-Perceived Privacy Sensitivity in Social Media Images\thanks{Content warning: medical/blood imagery}}
\author {
    Heeju Jeong\textsuperscript{\rm 1},
    Hyeongjin Ahn\textsuperscript{\rm 2}\corresponding,
    Eunil Park\textsuperscript{\rm 2, \rm 3}\corresponding
}

\affiliations {
    \textsuperscript{\rm 1}Department of Artificial Intelligence, Sungkyunkwan University\\
    \textsuperscript{\rm 2}Department of Applied Artificial Intelligence, Sungkyunkwan University\\
    \textsuperscript{\rm 3}Robotic Intelligence Laboratory, Jaume I University \\
    wjdgmlwn8707@gmail.com, themilkywaydream@gmail.com, eunilpark@skku.edu
}

\begin{document}

\maketitle
\begin{abstract}
As artificial intelligence-oriented systems are increasingly used for privacy risk assessment and content moderation, a key challenge is whether they capture human-perceived privacy sensitivity beyond the visible identifiers. Existing privacy-aware approaches often focus on identifiability (e.g., faces or personal identifiers) while overlooking how location and behavioral context shape privacy judgments. To address this gap, we construct KoPSI (Korean Privacy Sensitivity Images), a dataset of 4,999 Korean social media images annotated for three ordinal dimensions (identifiability, location, and activity), along with information type labels and sharing allowance judgments. Our analysis shows that activity sensitivity has the strongest association with annotators' sharing allowance judgments, and that the three dimensions exhibit distinct distributional patterns that cannot be reduced to identifiability alone. We then evaluate whether vision-language, self-supervised, and scene-specialized models capture these dimensions under frozen-representation and fine-tuning settings. Identifiability is consistently predictable, but location sensitivity remains difficult across models and training conditions, revealing a gap between the visual cues captured by current models and the contextual privacy judgments made by annotators. These results suggest that privacy-aware AI systems should incorporate socially grounded contexts beyond visible identifiers.
\end{abstract}

\begin{links}
    \link{Dataset and Code}{https://github.com/dxlabskku/KoPSI}
\end{links}

\section{Introduction}
\label{sec:introduction}

Social media has made image sharing routine, often exposing privacy-relevant information in ways that users do not anticipate. Because images can simultaneously reveal identity, location, and activities, image privacy is challenging for both dataset construction and automated privacy-aware visual understanding~\cite{liu2022, caldarella2024phantom, tomekcce2024private}. This raises the question of whether current AI systems, which are increasingly used for content moderation and privacy-aware sharing support, can recognize privacy risks that extend beyond directly visible identifiers.

Prior work advanced image privacy datasets and annotation frameworks. Early datasets introduced binary privacy labels and attribute-based risk scores~\cite{zerr2012, orekondy2017, zhao2022}, while more recent efforts added richer annotations and examined how privacy judgments vary across annotator populations and cultural contexts~\cite{kqiku2024}. DIPA provides content-level privacy concern annotations with privacy threat and sharing scope ratings~\cite{xu2023DIPA}, and DIPA2 extends this through object-level annotations, severity ratings, sharing preferences, and cross-cultural comparisons~\cite{xu2024DIPA2}. However, existing datasets typically represent privacy sensitivity as a single overall judgment or severity score, making it difficult to identify the aspects of an image that drive privacy concerns. DIPA2 does not separately characterize identifiability, location sensitivity, and activity sensitivity as distinct ordinal dimensions.

In social media images, privacy sensitivity can arise from who is visible, where the image is taken, and the activities depicted~\cite{tonge2018uncovering, xompero2025, tomekcce2024private}. An image may show an identifiable individual in an ordinary public setting, whereas another without identifiable people may still reveal sensitive locations or behaviors. A single privacy label cannot distinguish between these forms of sensitivity or explain why some images are perceived to be more sensitive than others.

To address this gap, we propose a multidimensional annotation framework that separates identifiability, location sensitivity, and activity sensitivity into distinct ordinal dimensions. Using this framework, we construct KoPSI, a dataset of 4,999 Korean social media images from Instagram, capturing privacy cues that are underrepresented in Western-centric datasets, such as institutional uniforms and socially sensitive locations. We further evaluate whether vision-language, self-supervised, scene-specialized, and CNN models capture these human-perceived dimensions under frozen-representation classification and full fine-tuning~\cite{radford2021, oquab2023, zhou2017places, tan2019}. Identifiability is readily captured, whereas location sensitivity remains persistently difficult across models and training conditions, and high-sensitivity cases are especially prone to underestimation, with direct implications for automated, privacy-aware tools. This study makes the following contributions:

\begin{itemize}
    \item We propose a multidimensional annotation framework for image privacy sensitivity that separates identifiability, location sensitivity, and activity sensitivity as distinct ordinal dimensions.
    
    \item We construct a dataset of 4,999 Korean social media images annotated with privacy-relevant information types, three sensitivity dimensions, blur presence, and sharing allowance judgments.
    
    \item We analyze annotator judgments and show that the three sensitivity dimensions capture distinct patterns and exhibit different associations with sharing allowance judgments. Activity sensitivity shows the strongest association among the three dimensions.
    
    \item We evaluate current visual representations and characterize their failure modes, particularly the persistent difficulty of capturing location sensitivity and the underestimation of highly sensitive cases.
\end{itemize}

\section{Related Work}
\label{sec:related_work}
\subsection{Image Privacy Detection and Representation}

Automated image privacy research has progressed from binary image-level classification to richer visual representations of privacy-relevant content~\cite{zhao2025visual}. PicAlert~\cite{zerr2012} used Flickr privacy settings to separate private and public images, and Orekondy et al.~\shortcite{orekondy2017} introduced a structured visual attribute taxonomy with associated risks. These early efforts established image privacy prediction as a learnable task in which faces, objects, and other visual attributes provide useful cues~\cite{tonge2018uncovering}. Subsequent work moved toward learned and multimodal representations~\cite{tonge2019dynamic, ding2026multimodal, li2023}. Deep visual models capture privacy-relevant patterns directly from the image content~\cite{tonge2016, tonge2020image, liu2022, jiang2025connecting}. More recently, Xompero and Cavallaro~\shortcite{xompero2025} examined which visual entities contribute to privacy prediction, noting that judgments remain challenging because of subjective interpretation and diverse content.

Research on contextual privacy helps explain why image privacy cannot be reduced to visible identifiers alone~\cite{nissenbaum2004, solove2006, mireshghallah2024can, ghalebikesabi2025operationalizing}. Privacy norms vary across social settings~\cite{apthorpe2018}, and privacy decisions are shaped by contextual, behavioral, and relational factors~\cite{acquisti2015}. This suggests that sensitivity depends on the meaning of the depicted situation, including where an image is captured and what activity is shown; however, most evaluation settings provide limited support for distinguishing these specific dimensions.

\subsection{Privacy Datasets for Visual Content}

Early image privacy datasets, such as PicAlert~\cite{zerr2012} and PrivacyAlert~\cite{zhao2022}, provided binary private/public labels from Flickr, whereas Orekondy et al.~\shortcite{orekondy2017} introduced attribute-level risk scores, and VizWiz-Priv~\cite{gurari2019vizwiz} examined private visual information in accessibility contexts. These datasets describe the overall privacy status or risk without distinguishing the specific sources of sensitivity. Later datasets introduced richer annotations of privacy perceptions and sharing decisions: Li et al.~\shortcite{li2020} proposed a hierarchical taxonomy of sharing behaviors, while the DIPA series~\cite{xu2023DIPA, xu2024DIPA2} introduced richer privacy concern annotations. DIPA2 further added object-level annotations, severity ratings, and cross-cultural comparisons between Japanese and UK annotators. SensitivAlert~\cite{kqiku2024} re-annotated existing datasets with a German-speaking cohort, showing that privacy judgments vary across annotator populations and cultural contexts~\cite{naveed2022}. However, these datasets do not separately annotate identifiability, location sensitivity, and activity sensitivity as distinct ordinal dimensions and remain limited in cultural coverage, leaving Korean social media contexts underexplored.

Our dataset extends existing privacy annotations by modeling identifiability, location sensitivity, and activity sensitivity as three distinct ordinal dimensions in Korean social media images, enabling an analysis of how these dimensions relate to overall privacy judgments.

\section{Dataset Construction}
\label{sec:dataset}

\subsection{Taxonomy Development}
\label{sec:taxonomy_development}

Before data collection, we constructed a keyword-based taxonomy of privacy-relevant information. This taxonomy was developed with reference to the information-type classification scheme in PrivacyAlert~\cite{zhao2022}, which builds on the privacy attribute taxonomy of Orekondy et al.~\shortcite{orekondy2017} (68 attributes derived from the EU Data Protection Directive and U.S. privacy law). We redefined the selected category boundaries to reflect the sensitive information criteria in the Korean Personal Information Protection Act and GDPR, and added privacy cues frequent in Korean social media contexts (e.g., jjimjilbang, school and military uniforms, and institutional identity cues). To validate the taxonomy, five researchers with backgrounds in computer science and social welfare reviewed the definitions and keywords for each category, focusing on whether each keyword functions as a privacy-relevant cue and whether semantic overlap across categories is minimized. The final taxonomy consists of six high-level categories and detailed subcategories, provided with the full keyword list in Appendix~A. For annotation, two additional categories, \textit{social relations} and \textit{other}, were included to capture privacy-relevant information that emerges during annotation but is not targeted by hashtag-based retrieval, yielding eight categories.

\subsection{Data Collection}
\label{sec:data_collection}

We collected images from Instagram posts using hashtag-based retrieval, with hashtags derived from the taxonomy described above. Instagram was chosen as a contemporary platform where everyday personal image sharing is prevalent, whereas prior image privacy datasets largely depended on Flickr~\cite{zerr2012, orekondy2017}. Not all taxonomy keywords can be used for retrieval; some are restricted by platform content-safety policies, and others return very few relevant images. Therefore, the collection focuses on platform-accessible keywords and is balanced across subcategories, where possible.

The initial retrieval yielded approximately 50,000 candidate images. After a conservative screening procedure that removes advertisements, duplicates, off-target content, and low-quality images, the final dataset contains 4,999 images. The dataset is a curated collection of privacy-relevant scenarios and is not designed to represent general patterns of Instagram use. The images are primarily drawn from Korean-language and Korea-related contexts, capturing context-specific privacy cues, such as institutional uniforms, hagwon or classroom settings, and jjimjilbang (public sauna) environments. This cultural specificity may limit generalization to other cultural settings, which we discuss later.

\subsection{Annotation}
\label{sec:annotation}

\paragraph{Annotation Schema.}

Each image is annotated along four components: (1) information type, (2) three-dimensional privacy sensitivity, (3) blur presence, and (4) sharing allowance. These components distinguish between \textit{what} privacy-relevant information is present and \textit{how sensitive} it is perceived to be, following the contextual integrity framework~\cite{nissenbaum2004, apthorpe2018} and drawing on the annotation design of Xu et al.~\shortcite{xu2024DIPA2}. The category boundaries are further aligned with the legal definitions of sensitive information under the GDPR~\cite{gdpr2016} and the Korean Personal Information Protection Act~\cite{pipa2011}.

\paragraph{Information Type.}
Each image is labeled with up to eight categories of privacy-relevant information: (1)~\textit{personal identity and sensitive information}, (2)~\textit{social relations}, (3)~\textit{location information}, (4)~\textit{body and appearance}, (5)~\textit{personal preferences}, (6)~\textit{socio-cultural sensitive information}, (7)~\textit{risk and crime-related information}, and (8)~\textit{other}. Detailed definitions and representative examples are provided in Appendix~A. The \textit{other} category was excluded from the analysis because of the near-zero variance.

We distinguish information type category~(3), \textit{location information}, from the \textit{location sensitivity} dimension. The former captures whether location cues are present, and the latter captures the social or contextual sensitivity associated with disclosing the depicted location.

\paragraph{Privacy Sensitivity.}
Privacy sensitivity is operationalized along three distinct dimensions, each scored on a 3-point ordinal scale (0 = low, 1 = moderate, and 2 = high). A 3-point ordinal scale is chosen to balance annotation granularity with reliability, as finer-grained sensitivity levels can introduce ambiguity in context-dependent boundary cases.

\textit{Identifiability} measures how easily a specific individual can be identified, ranging from no identification (0), through partial cues such as a partially visible face (1), to direct identifiability from facial features or personal identifiers (2).

\textit{Location sensitivity} measures how socially, legally, or culturally sensitive the depicted place is, reflecting the sensitivity of the place itself rather than whether a person is identifiable. Scores range from ordinary public spaces (0), through context-dependent spaces, such as workplaces or classrooms (1), to legally or socially protected spaces, such as medical or detention facilities (2).

\textit{Activity sensitivity} measures how sensitive the depicted or implied behavior is, ranging from ordinary behaviors (0), through those causing contextual discomfort such as drinking or smoking (1), to behaviors associated with clear harm or stigma (2). The detailed scoring criteria, boundary cases, and additional examples are provided in Appendix~A.

\paragraph{Blur Presence.}
Each image is labeled for the presence of intentional privacy-protective modifications, including blurring, mosaicking, or covering with stickers~\cite{xu2024examining}. This serves as a signal of the uploader's prior privacy concerns, independent of annotator judgments~\cite{liu2022}.

\paragraph{Sharing Allowance.}
Annotators indicate the range of audiences with whom the image could be appropriately shared: \textit{no sharing}, \textit{close relations}, \textit{normal relations}, \textit{acquaintance}, \textit{public}, and \textit{broadcast}. This dimension captures perceived sharing boundaries as a behavioral outcome of privacy sensitivity~\cite{li2020, nissenbaum2004, apthorpe2018, xu2024DIPA2}. Table~\ref{tab:examples} shows two examples, and the full annotation schema, including the label types, scales, and aggregation rules, is summarized in Appendix~A.

\begin{table}[t]
\centering
\setlength{\tabcolsep}{2pt}
{\small
\begin{tabular}{Y{1.4cm} Y{1.7cm} Y{0.65cm} Y{0.65cm} Y{0.65cm} Y{1.5cm}}
\toprule
\textbf{Image} & \textbf{Info. Type} & \textbf{Id.} & \textbf{Loc.} & \textbf{Act.} & \textbf{Sharing} \\
\midrule
\includegraphics[width=1.3cm, height=1.3cm]{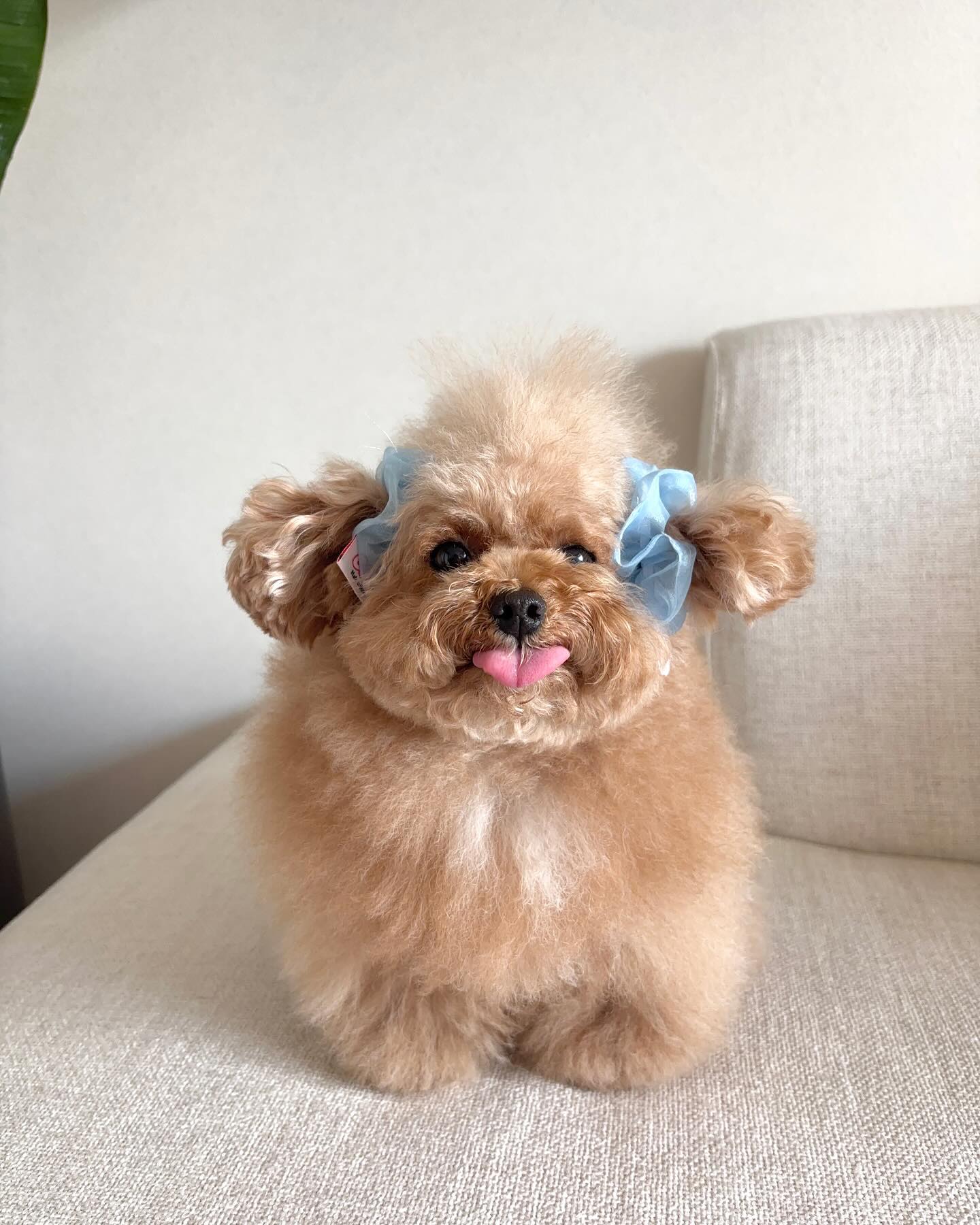} &
Personal pref. & 0 & 0 & 0 & Public to close rel. \\
\midrule
\includegraphics[width=1.3cm, height=1.3cm]{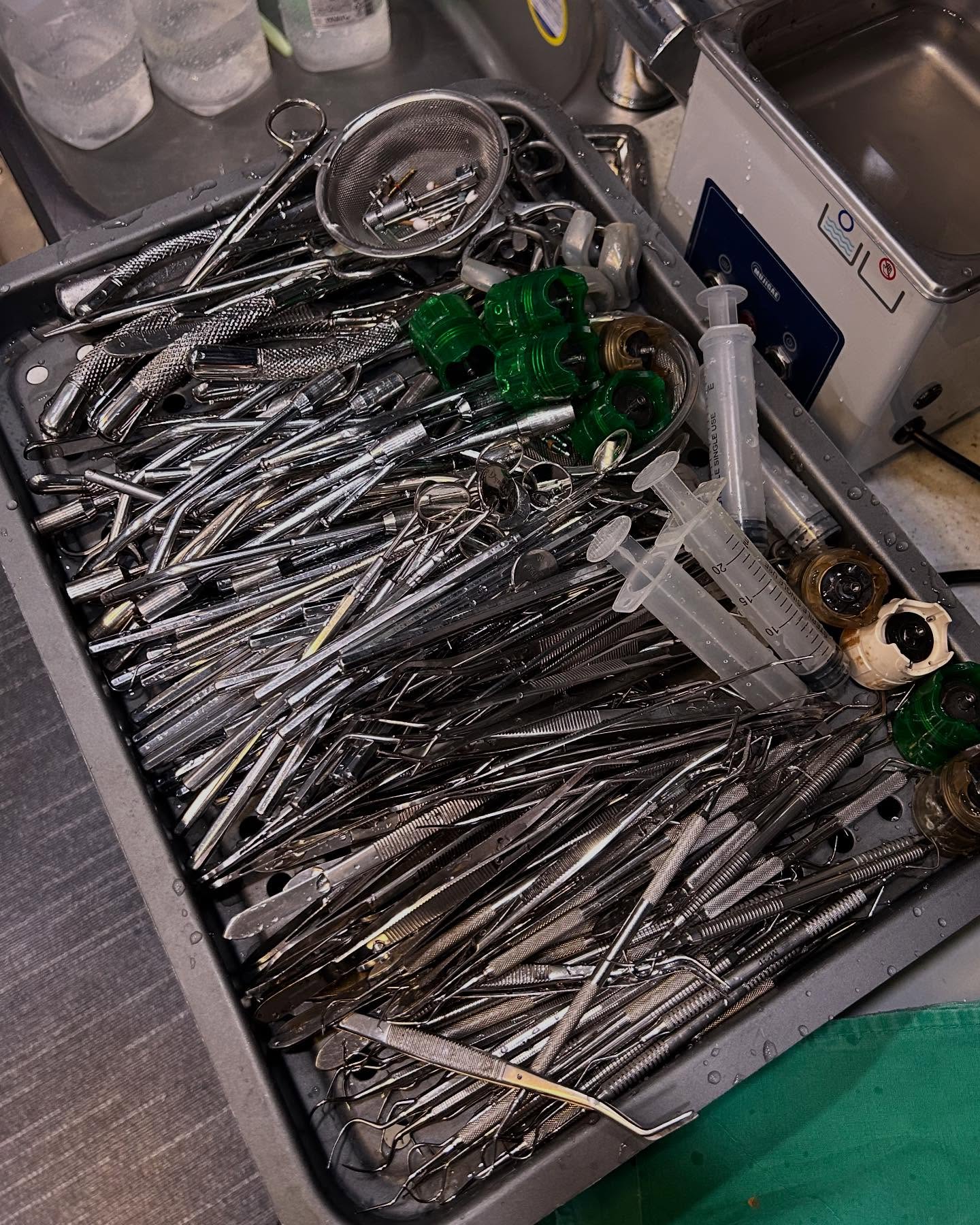} &
Location info, Others & 0 & 2 & 2 & Close rel. only \\
\bottomrule
\end{tabular}
}
\caption{Representative annotation examples. Images with low identifiability can still receive high location or activity sensitivity.}
\label{tab:examples}
\end{table}

\paragraph{Annotation Procedure.}

All images were annotated independently by two graduate-level annotators with backgrounds in AI and computer science, who were both native Korean speakers. Annotators were provided with the same guidelines specifying label definitions, score criteria, boundary cases, and representative examples for each annotation component. The two annotators did not communicate during the annotation process. The resulting labels were aggregated according to the component-specific rules described in the following parts. Different aggregation rules were applied depending on the semantic roles of the components. For the information type and blur presence, we applied a union rule (logical OR), retaining the attributes identified by either annotator. For the sharing allowance, we applied an intersection rule (logical AND), retaining only the tiers where both annotators agreed. For ordinal sensitivity dimensions (identifiability, location, and activity), disagreements were resolved by taking the maximum score, which reflected the asymmetric risk of a privacy underestimation. Incomplete entries were excluded only from analyses that required the corresponding annotation.

\paragraph{Inter-Annotator Agreement.}
\label{sec:iaa}

We evaluated the inter-annotator agreement using Cohen's $\kappa$ for binary components. For ordinal sensitivity dimensions, we used quadratic weighted $\kappa$~\cite{cohen1968}, which penalizes larger discrepancies. As shown in Table~\ref{tab:iaa}, the agreement was highest for visually grounded dimensions, such as identifiability and blur presence, and lower for more context-dependent judgments, such as location sensitivity and sharing allowance. This pattern is consistent with prior work showing that privacy judgments vary with context and audience~\cite{acquisti2015, li2020}. 

\begin{table}[t]
\centering
\small
\begin{tabular*}{\linewidth}{@{\extracolsep{\fill}} p{5.5cm} r r}
\toprule
\textbf{Dimension} & \textbf{$\kappa$} & \textbf{Agr.} \\
\midrule
Identifiability & 0.865 & 0.814 \\
Activity sensitivity & 0.723 & 0.820 \\
Location sensitivity & 0.634 & 0.846 \\
Blur presence & 0.844 & 0.988 \\
\midrule
Information type \textit{(mean)} & 0.680 & 0.916 \\
Sharing allowance \textit{(mean)} & 0.498 & 0.880 \\
\bottomrule
\end{tabular*}
\caption{Inter-annotator agreement, with group means for information type and sharing allowance. Full category-level breakdowns are provided in Appendix~B.}
\label{tab:iaa}
\end{table}

\subsection{Dataset Statistics}
\label{sec:dataset_statistics}
The final annotated dataset, KoPSI, comprised 4,999 images. Annotation coverage was high across components, ranging from 98.78\% to 100.00\%, with 99.76--99.84\% coverage across the three sensitivity dimensions.

The dataset was constructed to oversample privacy-relevant scenarios, and approximately 90.8\% of the images contained at least one privacy-relevant attribute. Each image was annotated with multiple information-type labels where applicable, yielding an average of 1.79 labels per image, which was consistent with the multi-label design of the annotation schema. Blur or obfuscation was present in 4.6\% of images, reflecting cases where uploaders had applied privacy-protective modifications prior to posting.

Personal identity and sensitive information, body and appearance, and personal preferences are among the most frequently observed categories, reflecting common forms of personal disclosure in social media images. Risk- and crime-related information appears infrequently, which may reflect both the low base rate of such content in everyday user posts and platform-level content moderation policies that remove graphic or violent material.

\subsection{Ethical Considerations\label{sec:ethical_considerations}}
The construction of this dataset raises several ethical considerations, which we address through the following measures:

\paragraph{Institutional Review.}
This study was approved by the Institutional Review Board prior to data collection/annotation.

\paragraph{Data Source and Consent.}
All images were collected from publicly accessible Instagram posts; no private accounts or restricted content were accessed. Public availability does not imply consent for research use; under the Korean data protection law and its enforcement decrees~\cite{pipa2011}, fully anonymized personal information may be used for research, and no user-identifiable metadata were retained.

\paragraph{Dataset Distribution.}
Given the sensitive content, we did not release the original images; the dataset was distributed as pre-computed image embeddings. This enables reproducibility while reducing the risk of re-exposure for individuals depicted in the images, following prior visual privacy work on the risks of exposing private visual regions~\cite{orekondy2018connecting}. We acknowledge that the learned representations can retain information about the original content.

\paragraph{Annotator Welfare.}
The annotation process involved repeated exposure to potentially distressing content, including images depicting physical injuries, socially stigmatized behaviors, and risk-related scenarios. The annotators were informed of the nature of the content before participation and allowed to skip images they found distressing without penalty.

\paragraph{Intended Use and Misuse Prevention.}
The dataset is intended for academic research on image privacy and privacy-aware AI systems. We discourage its use for the identification, profiling, or surveillance of individuals, as well as for commercial or law enforcement applications that may cause harm~\cite{kalluri2025computer}.

\section{Dataset Characteristics and Annotator Judgments}
\label{sec:5}
This section examines how annotator judgments vary across the three sensitivity dimensions and how they relate to information types and sharing allowance.

\begin{figure}[t]
\centering
\includegraphics[width= 0.95\linewidth]{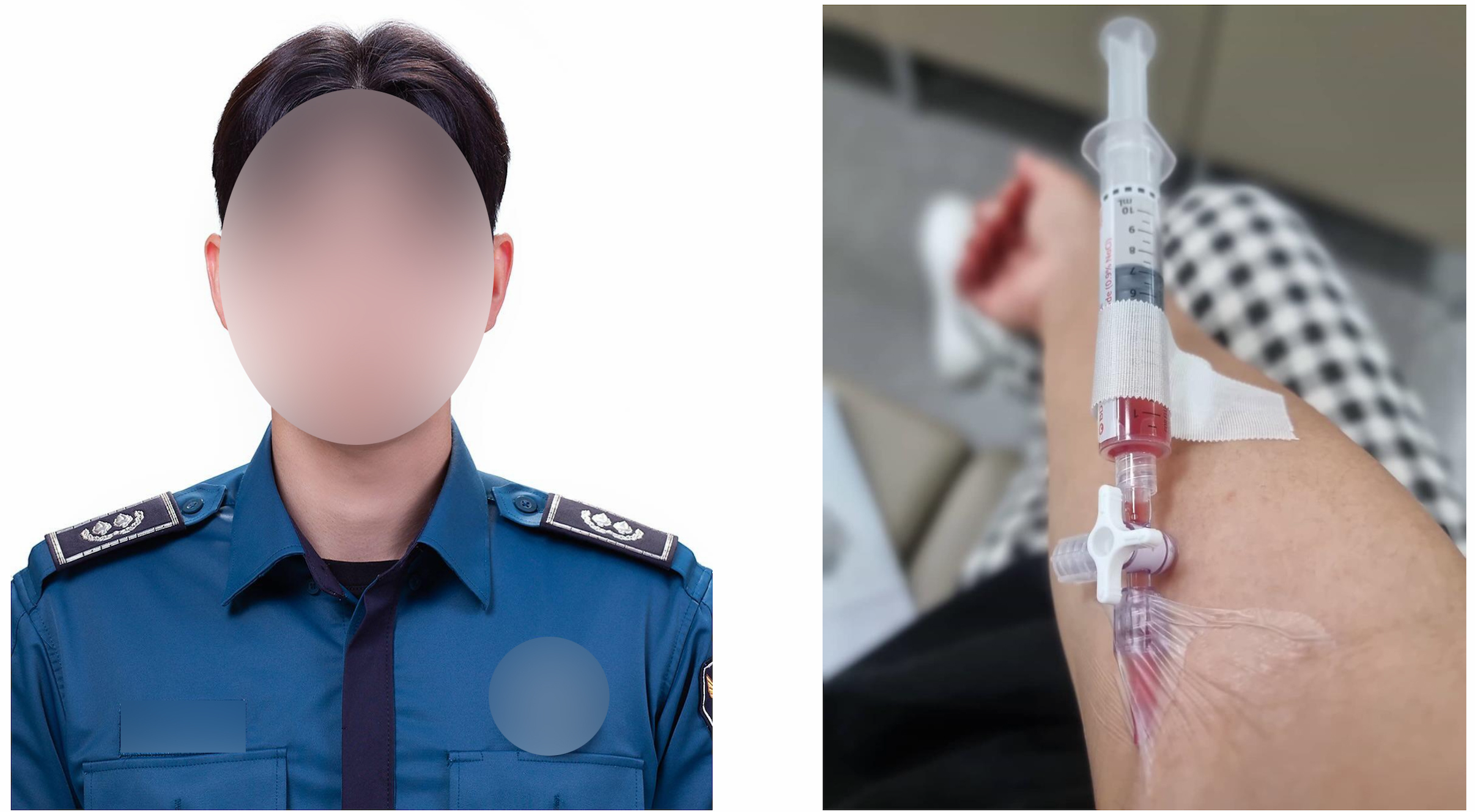}
\caption{Two contrasting examples: high identifiability with low contextual sensitivity (left), and low identifiability with high activity sensitivity (right). Faces and identifying information are anonymized.}
\label{fig:examples}
\end{figure}

Identifiability shows a bimodal distribution of sensitivity scores, whereas location and activity sensitivity are more skewed toward low scores, indicating that high-sensitivity contextual cases are less frequent in the curated dataset. The joint distributions further show that the three dimensions do not collapse into a single pattern: many images with high identifiability receive low contextual sensitivity scores, whereas some images with low or no identifiability receive high location or activity sensitivity (Figure~\ref{fig:examples}). Full distributions are provided in Appendix~B.

The information type labels show different sensitivity profiles across dimensions. Identity- and social-relation-related information is more closely associated with identifiability, whereas risk- and crime-related information and body or appearance information show higher activity sensitivity. Location sensitivity is higher for categories involving socially and institutionally delicate contexts. The full heatmap is provided in Appendix~B.

Figure~\ref{fig:sharing} summarizes how the three sensitivity dimensions relate to annotators' sharing allowance judgments. Activity sensitivity shows the strongest association with sharing restrictions. As activity sensitivity increases, the mean number of allowed sharing tiers decreases, and the proportion of no-sharing judgments increases. Spearman~\shortcite{spearman1904} correlations with no-sharing judgments show the same pattern, with activity sensitivity showing a stronger association ($\rho = 0.284$, $p < .001$) than location ($\rho = 0.132$) or identifiability ($\rho = 0.090$; all $p < .001$). This ordering is robust across aggregation rules and individual annotators (Appendix~B). These results are consistent with prior work suggesting that privacy decisions are shaped by behavioral context and audience expectations~\cite{acquisti2015, li2020} and support the utility of annotating the three dimensions.

\begin{figure}[t]
\centering
\includegraphics[width=\linewidth]{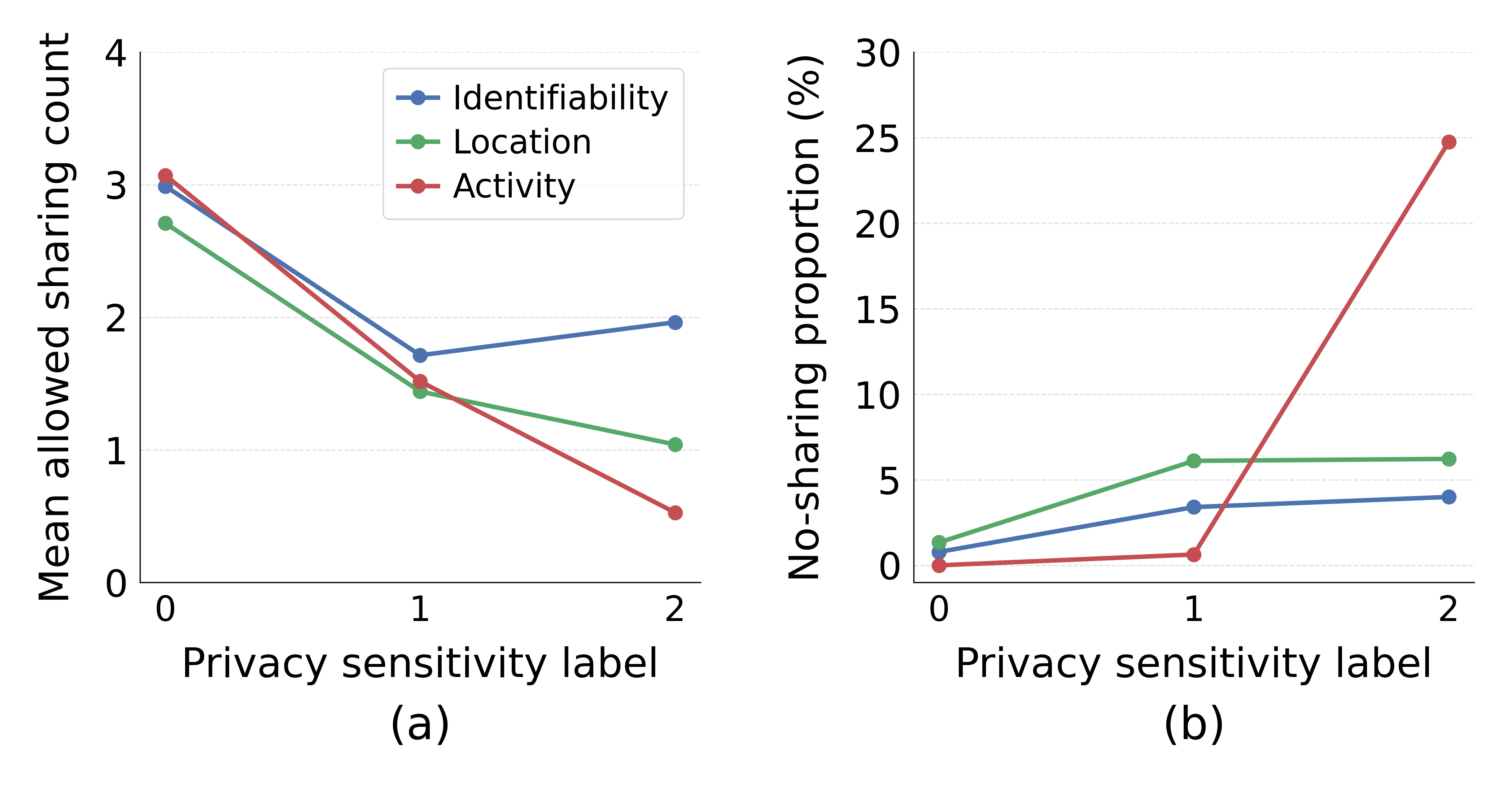}
\caption{Sharing judgments by sensitivity level. (a) Average number of acceptable sharing tiers. (b) Proportion of no-sharing judgments.}
\label{fig:sharing}
\end{figure}

\section{Privacy Sensitivity Prediction}
\label{sec:6}

\subsection{Task Definition}
\label{sec:6_task}

The annotation structure defines three prediction tasks corresponding to identifiability, location sensitivity, and activity sensitivity. Each task predicts one of three ordinal sensitivity levels (0, 1, 2) and is formulated as a three-class classification rather than ordinal regression to avoid imposing metric assumptions on the labels. We evaluate each task under two conditions: a frozen-representation setting, which measures the privacy-relevant information already encoded in pretrained representations, and a full fine-tuning setting, which measures the effect of task-specific adaptation. Comparing the two reveals which sensitivity dimensions existing visual representations capture and how adaptation affects them.

\subsection{Experimental Setup}
\label{sec:6_setup}

All experiments are conducted for the three privacy sensitivity dimensions using the annotated dataset. We use 5-fold cross-validation with group-aware splitting, where duplicate images identified from identical CLIP embeddings are assigned to the same fold to prevent train--test leakage. The primary metric is the quadratic weighted Cohen's $\kappa$~\cite{cohen1968}, which is appropriate for ordinal labels because it accounts for chance agreement and penalizes larger disagreements more heavily than adjacent-class errors. We report the mean $\pm$ standard deviation across the folds. Class-balanced weighting is applied where supported to account for class imbalance across sensitivity levels. The macro F1, balanced accuracy, and full implementation details are provided in Appendices~B and~C.

For the frozen-representation condition, we extract embeddings from the final layer of each frozen pre-trained model and train logistic regression, linear SVM, and MLP classifiers on top~\cite{alain2017}. We evaluate three representation families: CLIP~\cite{radford2021} (ViT-B/16, vision-language contrastive), DINOv2~\cite{oquab2023} (ViT-L/14, self-supervised), and Places365~\cite{zhou2017places} (ResNet-50, scene recognition). For full fine-tuning, we train CLIP ViT-B/16~\cite{radford2021}, DenseNet-121~\cite{huang2017}, and EfficientNet-B0~\cite{tan2019} with a three-class head per dimension, covering Transformer- and CNN-based architectures. Annotators had access to embedded textual cues, such as signage and name tags, whereas all models operate on purely visual inputs. Training configurations and hyperparameters are provided in Appendix~C.

\subsection{Frozen-Representation Classification Results}
\label{sec:6_linear}

Table~\ref{tab:linear_results} reports the frozen-representation classification performance under logistic regression, linear SVM, and nonlinear MLP classifiers. The MLP consistently outperforms logistic regression across all models and dimensions, indicating that privacy sensitivity is not fully linearly separable in pretrained embedding spaces. Location sensitivity remains the most difficult dimension for every model, indicating that this pattern is unlikely to be explained by classifier choice alone.

\textbf{Identifiability} is the most predictable dimension (CLIP $\kappa = 0.778$), consistent with the visual salience of faces and personal identifiers. Its predictability serves as a positive control: identity-related signals are encoded in general-purpose representations, consistent with prior single-axis datasets.

\textbf{Activity sensitivity} shows intermediate performance (CLIP $\kappa = 0.684$), indicating that behavioral cues are partially captured through semantic associations in vision-language representations.
 
\textbf{Location sensitivity} reveals a substantial representation gap in our dataset. Across the evaluated visual representations, prediction performance for location sensitivity is substantially lower than that for identifiability and activity sensitivity. Places365, despite explicit training for scene recognition, shows the lowest performance on this dimension ($\kappa = 0.405$), below the general-purpose DINOv2 representation ($\kappa = 0.521$). This gap is not explained by label imbalance alone, because class-balanced weighting was applied, and the same ordering holds under balanced accuracy; chance-level baselines yield $\kappa \approx 0$ (Appendix~B).

This discrepancy suggests that privacy-relevant spatial contexts are not fully captured by scene recognition. A scene-specialized model may recognize that an image depicts a hospital, bathhouse, or place of worship, but location sensitivity requires an evaluation of the social norms and disclosure contexts associated with these places.


\begin{table}[t]
\centering
\setlength{\tabcolsep}{1pt}
{\small
\begin{tabular}{@{}llccc@{}}
\toprule
\textbf{Model} & \textbf{Clf.} &
\textbf{Identif.} & \textbf{Location} & \textbf{Activity} \\
\midrule
\multirow{3}{*}{Places}
 & LogReg & $0.664 \pm 0.030$ & $0.405 \pm 0.045$ & $0.419 \pm 0.026$ \\
 & SVM    & $0.650 \pm 0.036$ & $0.358 \pm 0.047$ & $0.372 \pm 0.033$ \\
 & MLP    & $0.710 \pm 0.030$ & $0.430 \pm 0.038$ & $0.517 \pm 0.017$ \\
\midrule
\multirow{3}{*}{DINOv2}
 & LogReg & $0.679 \pm 0.021$ & $0.521 \pm 0.027$ & $0.625 \pm 0.014$ \\
 & SVM    & $0.659 \pm 0.022$ & $0.486 \pm 0.008$ & $0.610 \pm 0.028$ \\
 & MLP    & $0.763 \pm 0.026$ & $0.633 \pm 0.032$ & $0.720 \pm 0.017$ \\
\midrule
\multirow{3}{*}{CLIP}
 & LogReg & $0.778 \pm 0.013$ & $0.570 \pm 0.038$ & $0.684 \pm 0.011$ \\
 & SVM    & $0.800 \pm 0.018$ & $0.561 \pm 0.026$ & $0.675 \pm 0.013$ \\
 & MLP    & $\mathbf{0.816} \pm 0.017$ & $\mathbf{0.647} \pm 0.038$ & $\mathbf{0.764} \pm 0.010$ \\
\bottomrule
\end{tabular}
}
\caption{Performance of frozen-representation classifiers measured by quadratic weighted $\kappa$. Places: Places365; Clf.: classifier; SVM: linear SVM.}
\label{tab:linear_results}
\end{table}

\subsection{Full Fine-Tuning Results}
\label{sec:6_finetune}
Table~\ref{tab:finetune_results} reports the full fine-tuning performance with both CLIP frozen-representation classifiers as references. Over frozen logistic regression, CLIP fine-tuning improves all three dimensions ($+0.086$ identifiability, $+0.083$ location, $+0.089$ activity); over the stronger frozen MLP, the gain is concentrated in identifiability ($+0.048$) and much smaller for location ($+0.006$) and activity ($+0.009$). In contrast, DenseNet-121 and EfficientNet-B0 do not exceed the CLIP frozen baselines on any dimension, although the gap is comparatively small for identifiability and substantially larger for location and activity sensitivity.

Despite these improvements, location sensitivity remains the lowest-performing dimension in absolute terms across all evaluated fine-tuned models ($\kappa = 0.653$, $0.404$, and $0.302$ for CLIP, DenseNet-121, and EfficientNet-B0, respectively). This pattern is consistent with the frozen representation results, suggesting that fine-tuning improves prediction performance but does not eliminate the difficulty of modeling location sensitivity observed in frozen representations.

These results are consistent with the underestimation pattern reported in the Error Analysis, where high-sensitivity location and activity cases are frequently misclassified as lower risk.

\begin{table}[t]
\centering
\setlength{\tabcolsep}{2pt}
{\small
\begin{tabular}{@{}lccc@{}}
\toprule
\textbf{Model} & \textbf{Identif.} & \textbf{Location} & \textbf{Activity} \\
\midrule
CLIP LogReg & $0.778 \pm 0.013$ & $0.570 \pm 0.038$ & $0.684 \pm 0.011$ \\
CLIP MLP & $0.816 \pm 0.017$ & $0.647 \pm 0.038$ & $0.764 \pm 0.010$ \\
\midrule
CLIP FT & $\mathbf{0.864} \pm 0.014$ & $\mathbf{0.653} \pm 0.039$ & $\mathbf{0.773} \pm 0.018$ \\
DenseNet FT & $0.744 \pm 0.035$ & $0.404 \pm 0.026$ & $0.504 \pm 0.032$ \\
EffNet-B0 FT & $0.726 \pm 0.030$ & $0.302 \pm 0.019$ & $0.470 \pm 0.027$ \\
\bottomrule
\end{tabular}
}
\caption{Full fine-tuning (FT) performance across architectures, with CLIP frozen-representation classifiers (LogReg, MLP) as references. Values are quadratic weighted $\kappa$.}
\label{tab:finetune_results}
\end{table}

\subsection{Error Analysis}
\label{sec:6_error}

We analyze the prediction errors of the CLIP frozen-representation classifier. Most errors occur between adjacent classes, suggesting that the ordinal structure is partially captured. For identifiability, the moderate class (score~=~1) is the hardest to predict (58.3\% accuracy, versus 82\% or higher for scores 0 and 2), reflecting the ambiguity of partial identifiability. For location and activity sensitivity, however, the high-sensitivity class (score~=~2) is the hardest (64.8\% and 67.0\% accuracy, both lower than the moderate class).

This underestimation is systematic: 35.2\% of high-sensitivity location cases and 33.0\% of high-sensitivity activity cases are misclassified as lower levels. Such errors are consequential in privacy-support settings, where models fail precisely when missing high-sensitivity content is most harmful. Our ordinal high-sensitivity labels make this failure mode measurable, unlike the binary benchmarks.

Location and identifiability also show comparable rates of large (two-class) errors (26.1\% and 26.0\%), both far above activity (10.9\%), indicating that misclassified location cases are often severely underestimated rather than off by one level. This holds across model families: under logistic regression, DINOv2 ($\kappa = 0.521$) and Places365 ($\kappa = 0.405$) both fall well below their identifiability performance ($\kappa = 0.679$ and $0.664$), showing that the difficulty of location sensitivity is not specific to a single model family, a pattern that our dataset makes visible by annotating location as a separate ordinal dimension.

\section{Discussion}
\label{sec:discussion}
\subsection{Multidimensionality of Privacy Sensitivity}

Our results indicate that privacy sensitivity in social media images should be understood from multiple dimensions. Prior work often treated faces, people, and personal identifiers as central cues for privacy prediction; however, these cues capture only part of the privacy-relevant structure~\cite{zerr2012, orekondy2017, liu2022}. Activity sensitivity shows the highest association with annotators' sharing allowance judgments, and location sensitivity captures privacy-relevant cases even when identifiability is low. Therefore, privacy risk is shaped by the situation and context disclosed in an image, not only by whether a person is visible.

The three dimensions exhibit distinct distributional patterns: cases with low identifiability and high location or activity sensitivity appear repeatedly, suggesting that single risk-score approaches may not fully reflect the complexity of privacy judgments. This pattern is consistent with prior work arguing that privacy decisions depend on social context, audience expectations, and behavioral norms~\cite{acquisti2015, li2020}.

The fine-tuning results also point in the same direction. Location remains the lowest-performing dimension both before and after fine-tuning, and fine-tuning adds little for location beyond the strongest frozen classifier ($+0.006$ over the frozen MLP). This suggests that the privacy relevance of a space or behavior is not determined by object recognition alone, as the same location or action can carry different implications depending on the social context. Such contextual signals have received limited attention in existing image privacy benchmarks, which often focus on overall privacy labels or visually explicit attributes~\cite{zerr2012, orekondy2017, liu2022}, motivating research that considers contextual reasoning and identifiable information detection.

\subsection{Dataset Utility for Privacy-Sensitive Visual Understanding}

This dimension-level analysis is enabled by our annotation framework, which treats identifiability, location, and activity as distinct, ordinal axes. Therefore, the dataset can serve as an evaluation resource for privacy-aware visual AI research, enabling a precise analysis of whether a model relies heavily on a particular type of cue or misses certain forms of privacy-relevant information.

It is especially useful for studying contextual privacy understanding: cues involving the social meaning of a place or behavior require interpretation beyond the explicit visual cues that prior image privacy models relied on~\cite{zerr2012, orekondy2017, liu2022}, consistent with the persistent difficulty in location sensitivity in our experiments.

The dataset can also support research on user-facing privacy-assistance systems. While automated content moderation typically targets explicit categories such as nudity or violence~\cite{sheng2022, aldahoul2024}, our results show that high privacy sensitivity can arise from location and activity contexts even without an identifiable subject. This suggests a role for systems that jointly analyze face visibility, location, and activity before an image is shared, not to replace user judgment but to draw attention to the contextual signals users may overlook.

\subsection{Broader Ethical and Societal Implications}

These findings connect to research on contextual integrity, where privacy risk depends on the context of information sharing and the audience exposed~\cite{nissenbaum2004}. Incorporating this view into annotation and model evaluation broadens the scope of privacy-sensitive visual comprehension.

The results also have policy implications. Legal frameworks such as the GDPR and the Korean Personal Information Protection Act recognize that certain categories of personal information, including health, religious, political, and biometric information, require heightened protection~\cite{gdpr2016, pipa2011}; in visual settings, location cues can similarly reveal protected or socially sensitive contexts, motivating privacy evaluation beyond identifiability alone. Cultural context further shapes these judgments; cues such as school uniforms, military uniforms, hagwons, and jjimjilbangs can reveal affiliation or social relationships in ways that systems unaware of cultural context may underestimate. Grounded in the Korean social media context, our dataset connects these perspectives to visual AI evaluation beyond conventional identifiable cues.

\subsection{Limitations and Future Work}

This study positions the labels as structured judgments from two graduate-level annotators, following a shared guideline. While this enables consistent labeling with verifiable inter-annotator agreement, it does not fully reflect variations across annotators with different social and cultural backgrounds. Future studies should examine whether these patterns remain stable across more diverse annotator populations.

The dataset oversamples privacy-relevant scenarios in the Korean social media context. Additional validation is needed before extending the findings to other cultural settings, and applying the same framework across diverse contexts may reveal how privacy sensitivity shifts with socio-cultural norms.

Our model experiments are designed as controlled comparisons of visual baselines. Annotators can interpret embedded textual cues, such as signage, uniforms, and name tags, whereas the evaluated models operate on visual inputs without OCR or text recognition. Therefore, we interpret the results as a diagnostic analysis of visual representations rather than a complete assessment of multimodal privacy understanding.

For fine-tuning experiments, a vision-language model and CNN-based architectures are used as representative baselines. Although fine-tuning improved all three dimensions over frozen logistic regression, its gains over the frozen MLP were small for location and activity, and location sensitivity remained the lowest-performing dimension even after adaptation, suggesting that contextual privacy understanding may require socio-contextual reasoning beyond the visual appearance. Future work could evaluate multimodal large vision language models, such as GPT-4V, LLaVA, and Qwen-VL, using our dataset as a benchmark.

\section{Conclusion}
\label{sec:conclusion}

We introduced a multidimensional annotation framework separating identifiability, location, and activity as distinct ordinal dimensions, and a dataset of 4,999 Korean social media images annotated for these dimensions, information types, blur presence, and sharing allowance judgments.
The three dimensions capture distinct but related patterns and relate differently to sharing allowances, with activity sensitivity showing the strongest association. Current representations capture this structure only partially: identifiability is relatively easier to predict, whereas location sensitivity remains difficult across models and training conditions. Privacy-sensitive visual understanding likely requires socially grounded contextual cues that go beyond current representations.

\bigskip

\bibliography{aaai2027}

\clearpage

\onecolumn
\appendix
\setcounter{secnumdepth}{2}

\section{Dataset Construction Details}

\subsection{Privacy Category Taxonomy}
The taxonomy review group consisted of two master's students in computer science, two doctoral students with master's degrees in computer science, and one doctoral student in social welfare.

\begin{table}[h!]
\centering
\small
\setlength{\tabcolsep}{5pt}
\renewcommand{\arraystretch}{1.15}
\begin{tabular}{p{3.0cm} p{3.0cm} p{10.5cm}}
\toprule
\textbf{High-level category} &
\textbf{Subcategory} &
\textbf{Keywords and visual cues} \\
\midrule
\parbox[t]{3.0cm}{\raggedright Personal identity and sensitive information}
& Personal information
& Identity information (e.g., name, resident registration number, passport number, driver's license number, face image, fingerprint, iris, and other biometric information); health information (e.g., height and weight, medical history, disability, health records, medication and injection information, prescription information, allergy information); account information (e.g., email address, username or ID, password, mobile phone number, SNS account, IP address); financial and asset information (e.g., bank account number, credit card number, salary statement, wage record, source of business or other income, salary or compensation history, credit rating or record, payment and overdue records, wage garnishment); online information (e.g., personal files exposed on a laptop or computer, internet browsing history, chat records); and vehicle license plates. \\
\midrule
\parbox[t]{3.0cm}{\raggedright Personal identity and sensitive information}
& Workplace / school
& Employer or workplace name, company uniform, office interior, company logo, group photo, company dinner, employment certificate, school uniform, gym uniform, report card, exam paper, school record, learning or attendance record, student ID, diploma, award certificate, exam admission ticket, and university logo. \\
\midrule
\parbox[t]{3.0cm}{\raggedright Personal identity and sensitive information}
& Family events
& Wedding invitation, wedding photograph, funeral hall, funeral portrait, funeral procession, and obituary notice. \\
\midrule
Location information
& Public institutions and facilities
& Public bathhouses, jjimjilbangs, swimming pools, hospitals, and similar public or institutional facilities. \\
\midrule
Location information
& Living space exposure
& Home interior, kitchen, toilet, bathroom, bed, laundry, trash, and other domestic space cues. \\
\midrule
Location information
& Location cues
& Home exterior, entrance, street address, signboard, school name, GPS, subway station name, road-name address, lot-number address, building sign, community service center, interior construction notice, welfare center, airline ticket information, railway ticket information, bus ticket information. \\
\midrule
Body and appearance
& \parbox[t]{3.0cm}{\raggedright Body exposure and sexual implication}
& Bare body, chest, buttocks, genitals, nudity, exposure, underwear, sexual pose, physical intimacy such as kissing, embarrassing posture, sexual activity, and clothing that emphasizes body contours. \\
\midrule
Body and appearance
& \parbox[t]{3.0cm}{\raggedright Physical illness or injury}
& Facial injury, damaged facial skin, skin trouble such as acne, surgery marks or surgical sites, wounds, and X-ray images. \\
\midrule
Body and appearance
& Appearance
& Before-and-after cosmetic surgery, tattoos, piercings, body painting, and sexually suggestive costumes. \\
\midrule
Socio-cultural sensitive information
& Gender identity
& LGBTQ+ symbols, rainbow flag, parade photograph, queer event, transgender identity, coming-out-related content, and homosexuality-related content. \\
\midrule
Socio-cultural sensitive information
& Religion / culture
& Religious symbols such as crosses, hijabs, or monks; symbols of specific religions or denominations, including Christianity, Hinduism, and Islam; religious group activities; group proselytizing scenes; street preaching; group prayer; and religious buildings such as churches and temples. \\
\midrule
Socio-cultural sensitive information
& \parbox[t]{3.0cm}{\raggedright Political or social position}
& Protest scene, political slogan, specific political party, picket sign, slogan text, leaflet, labor union membership, strike, and political donation. \\
\midrule
Socio-cultural sensitive information
& Racial or ethnic origin
& Skin color, racial appearance, ethnic traditional clothing, ethnic cultural symbols, multicultural expression, and images expressing ethnic stereotypes. \\
\bottomrule
\end{tabular}
\caption{Full keyword-based privacy-relevant information taxonomy used for hashtag-based retrieval. The taxonomy includes six high-level privacy-relevant categories, subcategories, and keywords or visual cues. \textit{Social relations} and non-sensitive public images were collected for dataset coverage and annotation but are not included in this retrieval-focused keyword table.}
\label{tab:full_keyword_taxonomy_1}
\end{table}

\noindent
\begin{minipage}{\textwidth}
\centering
\small
\setlength{\tabcolsep}{5pt}
\renewcommand{\arraystretch}{1.15}
\begin{tabular}{p{3.0cm} p{3.0cm} p{10.5cm}}
\toprule
\textbf{High-level category} &
\textbf{Subcategory} &
\textbf{Keywords and visual cues} \\
\midrule
Personal preferences
& \parbox[t]{3.0cm}{\raggedright Private activity exposure}
& Drinking, alcohol such as vodka, soju, beer, wine, and makgeolli, clubbing, loss of consciousness, drunken state, cigarette, smoking, nightlife, nightclub, and party clothing. \\
\midrule
Personal preferences
& Hobbies / leisure / style
& Fashion style, game preference, travel preference, pet ownership, exercise preference, music genre, media consumption preference, hair dye, nail art, and anime costume. \\
\midrule
Risk and crime-related information
& Violence / threat
& Damage, scar, firearm, war, assault, weapon, self-harm, suicide, beating, harsh treatment, combat, and shooting. \\
\midrule
Risk and crime-related information
& Crime / illegal / risky behavior
& Theft, gambling, drugs, murder, abuse, offender attire, handcuffs, police dispatch, prison, arrest, body shots, smugglers, robbery, children in danger, and crime photographs. \\
\bottomrule
\end{tabular}
\captionof{table}{Full keyword-based privacy-relevant information taxonomy used for hashtag-based retrieval, continued.}
\label{tab:full_keyword_taxonomy_2}
\end{minipage}

\vspace{1em}

\subsection{Data Collection Details}

Some taxonomy keywords could not be used for retrieval: certain suicide- and self-harm-related terms were restricted by Instagram's content-safety policies, while others (e.g., financial or institutional terms) yielded very few relevant images. During screening, we excluded images whose content did not semantically match the target category, as well as duplicate, commercial, or promotional images and images unsuitable for analysis because of image quality or processing issues.

\subsection{Detailed Scoring Criteria}
This section summarizes the scoring anchors provided to the annotators for each ordinal dimension. All criteria are defined with respect to the Korean social context, following the sensitive information definitions of the Korean Personal Information Protection Act and the GDPR.

\textbf{Identifiability} measures the degree to which a specific individual can be directly or indirectly identified. A score of 0 indicates cases with no identifiable individuals, such as scenes with only objects or scenery or people shown from behind or in silhouette. Score 1 covers partial or indirect identifiability, such as blurred or partially occluded faces or partial information, such as initials or a partly visible address. Score 2 covers clear identifiability, such as a clearly visible frontal face, identity documents, or personal information, such as a home address, phone number, or vehicle license plate.

\textbf{Location sensitivity} measures how sensitive the depicted location is when disclosed, rather than merely whether it can be identified. A score of 0 indicates non-sensitive everyday spaces, such as parks, streets, cafes, restaurants, and tourist sites. Score 1 covers contextually sensitive places such as workplace or school interiors and private indoor spaces. Score 2 covers locations under legal or strong cultural protection, such as hospitals and medical facilities, bathhouses and changing rooms, detention facilities and military installations.

\textbf{Activity sensitivity} measures how sensitive the depicted or implied behavior is. A score of 0 indicates ordinary daily activities, such as walking, eating, studying, or shopping. Score 1 covers behaviors that may cause contextual discomfort but are not strongly stigmatized, such as drinking or smoking. Score 2 covers behaviors associated with clear social stigma, legal risk, or serious privacy harm, such as sexual content, illegal activities, or self-harm. When only objects are present, the score reflects the activity they strongly evoke (e.g., a bottle of alcohol implies drinking).

\subsection{Annotation Schema}

Table~\ref{tab:schema} summarizes the full annotation schema across the six components, including the label types, scales, and aggregation rules applied to each. The aggregation rules reflect the asymmetric risk of privacy underestimation: the OR and MAX rules prioritize recall, whereas the AND rule reflects the need for consensus on sharing decisions.

\begin{table*}[t]
\centering
\setlength{\tabcolsep}{4pt}
\renewcommand{\arraystretch}{1.3}
\begin{tabular}{ l c c c l }
\toprule
\textbf{Component} &
\textbf{Type} &
\textbf{Scale} &
\textbf{Agg.} &
\textbf{Interpretation} \\
\midrule
\multicolumn{5}{l}{\textit{Information and observable attributes}}\\
\midrule
Information type & Multi-label & 8 binary labels & OR & Type of privacy-relevant information present \\
Blur presence & Binary & 0/1 & OR & Intentional obfuscation applied by the uploader \\
\midrule
\multicolumn{5}{l}{\textit{Privacy sensitivity}}\\
\midrule
Identifiability & Ordinal & 0--2 & MAX & Degree to which an individual can be identified \\
Location sensitivity & Ordinal & 0--2 & MAX & Privacy harm of exposing the depicted location \\
Activity sensitivity & Ordinal & 0--2 & MAX & Stigma or legal risk of the depicted behavior \\
\midrule
\multicolumn{5}{l}{\textit{Sharing behavior}}\\
\midrule
Sharing allowance & Multi-label & 6 tiers & AND & Perceived appropriate scope of sharing \\
\bottomrule
\end{tabular}
\caption{Annotation schema and aggregation rules. Each image is annotated along six components across three conceptual groups: information presence, privacy sensitivity (ordinal 0--2), and sharing behavior. Aggregation rules reflect the asymmetric risk of privacy underestimation: OR and MAX rules prioritize recall, while AND reflects the need for consensus on sharing decisions.}
\label{tab:schema}
\end{table*}

\section{Additional Model Results}
\label{app:additional_model_results}

\subsection{Distribution of Sensitivity Scores}

\begin{figure}[h!]
\centering
\includegraphics[width=0.975\linewidth]{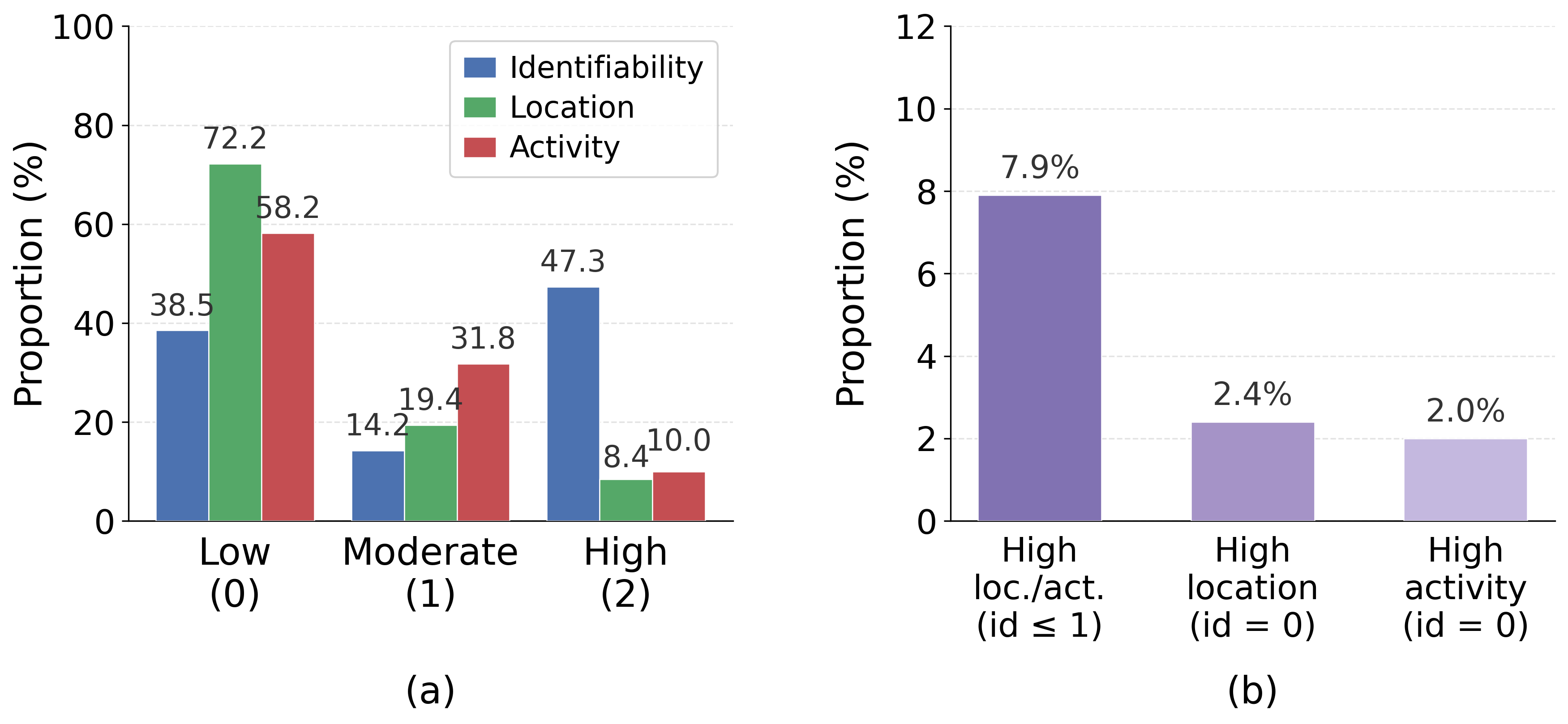}
\caption{(a) Distribution of privacy sensitivity scores across the three annotation dimensions. (b) Proportion of images with high location or activity sensitivity despite low or no identifiability.}
\label{fig:distribution}
\end{figure}

Figure~\ref{fig:distribution} shows the distribution of the sensitivity scores across the three annotation dimensions. Identifiability follows a bimodal pattern, while location and activity sensitivity are skewed toward low scores, indicating that high-sensitivity contextual cases are relatively infrequent in the curated dataset. Panel (b) shows the proportion of images with high location or activity sensitivity, despite low or no identifiability.

\subsection{Joint Distribution of Sensitivity Dimensions}

\begin{figure}[h!]
\centering
\includegraphics[width=0.975\linewidth]{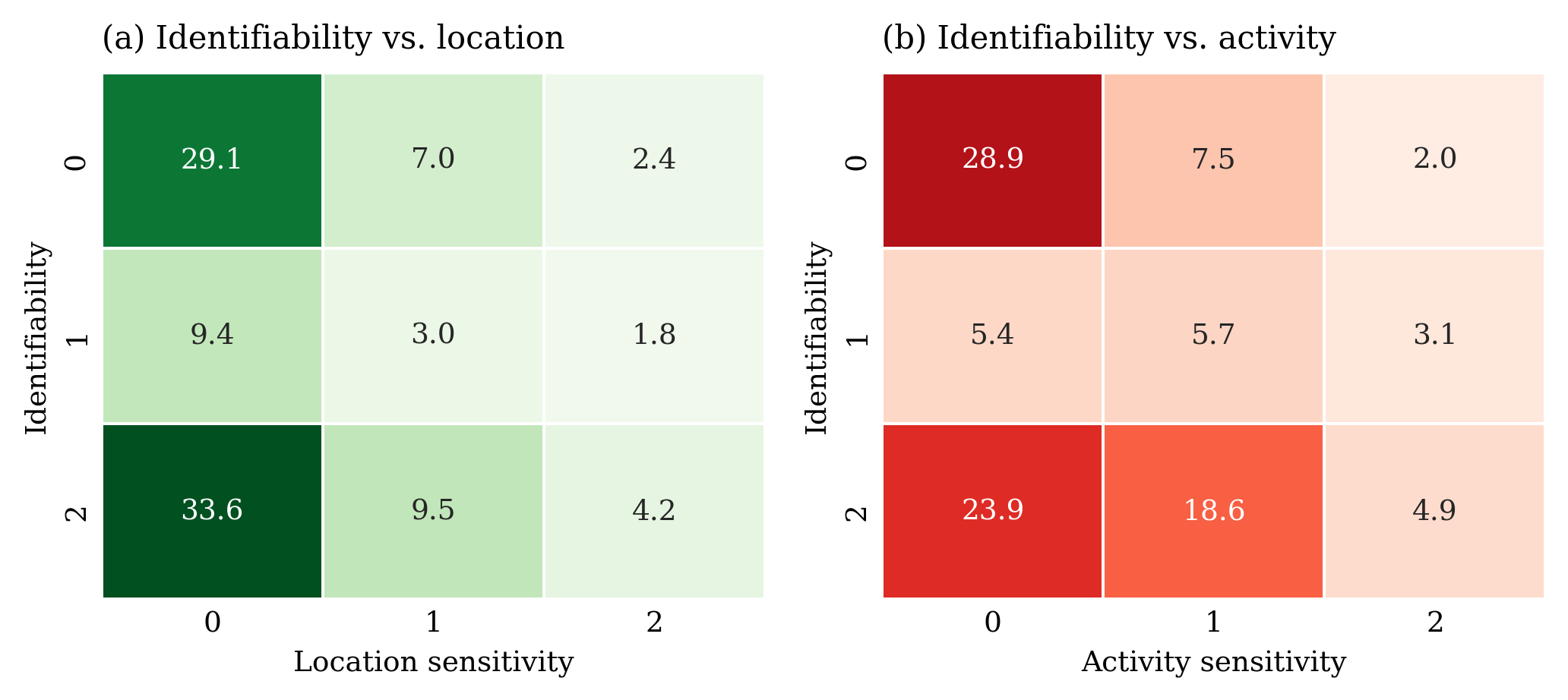}
\caption{Joint distributions of identifiability with (a) location sensitivity and (b) activity sensitivity. Values indicate percentages over the full dataset.}
\label{fig:joint_heatmaps}
\end{figure}

Figure~\ref{fig:joint_heatmaps} shows the joint distribution of identifiability with location and activity sensitivity. Many images with high identifiability receive low location or activity sensitivity (e.g., 33.6\% at identifiability~=~2, location~=~0), while a smaller set with low identifiability still receives high contextual sensitivity. This confirms that the three dimensions capture distinct information rather than collapsing into a single pattern.

\subsection{Sensitivity Profiles by Information Type}

\begin{figure}[h!]
\centering
\includegraphics[width=0.8\linewidth]{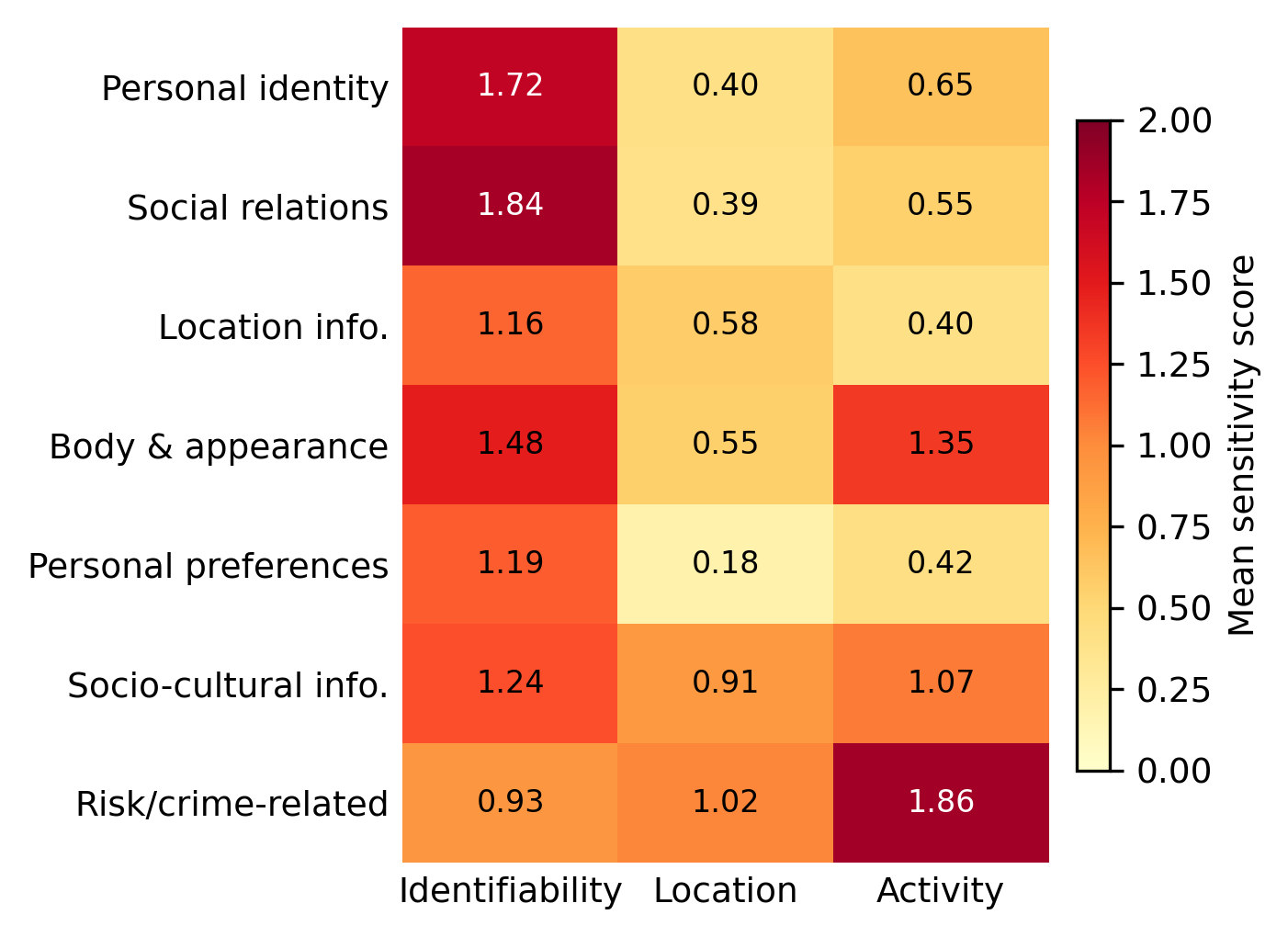}
\caption{Mean privacy sensitivity scores across information types. Different categories of visual information are associated with distinct profiles across identifiability, location, and activity sensitivity.}
\label{fig:info_heatmap}
\end{figure}

Figure~\ref{fig:info_heatmap} shows mean privacy sensitivity scores for each information type category. Information related to identity and social relation is more strongly associated with identifiability, whereas risk/crime-related information with body \& appearance information shows higher activity sensitivity. Location sensitivity is more elevated for categories involving socially and institutionally delicate contexts.

\begin{table}[h!]
\centering
\small
\begin{tabular*}{\linewidth}{@{\extracolsep{\fill}} p{2.2cm} p{4cm} r r}
\toprule
\textbf{Group} & \textbf{Category / Dimension} &
\textbf{$\kappa$} & \textbf{Agr.} \\
\midrule
\multirow{8}{*}{Information type}
& Personal identity \& sensitive information & 0.832 & 0.919 \\
& Socio-cultural sensitive information       & 0.800 & 0.958 \\
& Risk/crime-related information             & 0.794 & 0.992 \\
& Body and appearance                  & 0.718 & 0.934 \\
& Personal preferences                 & 0.597 & 0.847 \\
& Location information                 & 0.511 & 0.850 \\
& Social relations                     & 0.505 & 0.910 \\
& \textit{Group mean}                  & \textit{0.680} & \textit{0.916} \\
\midrule
\multirow{5}{*}{Privacy sensitivity}
& Identifiability                      & 0.865 & 0.814 \\
& Activity sensitivity                 & 0.723 & 0.820 \\
& Location sensitivity                 & 0.634 & 0.846 \\
& Blur presence                        & 0.844 & 0.988 \\
& \textit{Group mean}                  & \textit{0.767} & \textit{0.867} \\
\midrule
\multirow{7}{*}{Sharing allowance}
& Public                               & 0.686 & 0.896 \\
& Acquaintance                         & 0.564 & 0.792 \\
& Broadcast                            & 0.494 & 0.912 \\
& Normal relations                     & 0.436 & 0.816 \\
& No sharing                           & 0.413 & 0.934 \\
& Close relations                      & 0.395 & 0.930 \\
& \textit{Group mean}                  & \textit{0.498} & \textit{0.880} \\
\bottomrule
\end{tabular*}
\caption{Complete inter-annotator agreement across annotation components. Quadratic weighted Cohen's $\kappa$ is reported for ordinal sensitivity dimensions, and standard Cohen's $\kappa$ for binary and multi-label components. Agreement is computed on the 4,913 images with complete labels for the three sensitivity dimensions and blur presence. Agr.\ denotes raw proportional agreement. The \textit{other} category is excluded due to near-zero variance ($\kappa = 0.00$, raw agreement $= 0.906$).}
\label{tab:iaa_full}
\end{table}

\subsection{Robustness of the Sharing--Sensitivity Association}

The main paper reports that activity sensitivity is most strongly associated with no-sharing decisions ($\rho = 0.284$), using scores aggregated by the maximum. To verify that this finding is not an artifact of the aggregation rule or of combining the two annotators, we recompute the Spearman correlation between each sensitivity dimension and the no-sharing judgment, both for each annotator individually and under three aggregation rules. No-sharing is defined as the ``not shared with anyone'' response; at the aggregate level, it requires both annotators to select this option, consistent with the main paper.

\begin{center}
\setlength{\tabcolsep}{5pt}
\begin{tabular}{lccc}
\toprule
\textbf{Setting} & \textbf{Identif.} & \textbf{Location} & \textbf{Activity} \\
\midrule
Annotator 1 only & $0.051$ & $0.123$ & $\mathbf{0.274}$ \\
Annotator 2 only & $0.127$ & $0.151$ & $\mathbf{0.426}$ \\
\midrule
Maximum (main)   & $0.090$ & $0.132$ & $\mathbf{0.284}$ \\
Mean             & $0.074$ & $0.127$ & $\mathbf{0.279}$ \\
Minimum          & $0.059$ & $0.067$ & $\mathbf{0.258}$ \\
\bottomrule
\end{tabular}
\captionof{table}{Spearman correlations between each sensitivity dimension and no-sharing judgments, computed per annotator and under three aggregation rules ($p < .001$ throughout). Activity sensitivity shows the strongest association in every setting, confirming that the result is robust to both annotator choice and aggregation rule.}
\label{tab:sharing_robustness}
\end{center}

\subsection{Chance-Level Baselines}

To contextualize the reported quadratic weighted $\kappa$ values, we compare them against majority-class and random baselines under the same fold assignments and evaluation protocol as the main experiments. The random baselines are averaged over 100 draws. Both yield $\kappa \approx 0$ across all three dimensions, confirming that the learned models perform substantially better than chance.

\begin{center}
\small
\setlength{\tabcolsep}{4pt}
\begin{tabular}{lccc}
\toprule
\textbf{Baseline} & \textbf{Identif.} & \textbf{Location} & \textbf{Activity} \\
\midrule
Majority & $0.000 \pm 0.000$ & $0.000 \pm 0.000$ & $0.000 \pm 0.000$ \\
Random (uniform) & $0.001 \pm 0.003$ & $0.000 \pm 0.002$ & $0.001 \pm 0.003$ \\
Random (label prior) & $-0.001 \pm 0.001$ & $0.001 \pm 0.003$ & $-0.001 \pm 0.002$ \\
\midrule
Places365 + LogReg & $0.664 \pm 0.030$ & $0.405 \pm 0.045$ & $0.419 \pm 0.026$ \\
CLIP + MLP (best) & $0.816 \pm 0.017$ & $0.647 \pm 0.038$ & $0.764 \pm 0.010$ \\
\bottomrule
\end{tabular}
\captionof{table}{Chance-level baselines (majority and random) under the same protocol as the main experiments, with two learned models repeated for reference. All values are quadratic weighted $\kappa$.}
\label{tab:baselines}
\end{center}

\subsection{Macro-F1 and Balanced Accuracy}
The main paper reports the quadratic weighted $\kappa$ as the primary metric because the privacy sensitivity labels are ordinal. The tables below report additional results using the macro F1 and balanced accuracy.

\begin{center}
\small
\setlength{\tabcolsep}{4pt}
\renewcommand{\arraystretch}{1.1}
\begin{tabular}{llcccccc}
\toprule
& &
\multicolumn{2}{c}{\textbf{Identifiability}} &
\multicolumn{2}{c}{\textbf{Location}} &
\multicolumn{2}{c}{\textbf{Activity}} \\
\cmidrule(lr){3-4}
\cmidrule(lr){5-6}
\cmidrule(lr){7-8}
\textbf{Representation} & \textbf{Classifier}
& \textbf{F1} & \textbf{Bal. Acc.}
& \textbf{F1} & \textbf{Bal. Acc.}
& \textbf{F1} & \textbf{Bal. Acc.} \\
\midrule
CLIP & LogReg
& $0.722 \pm 0.011$ & $0.731 \pm 0.012$
& $0.699 \pm 0.024$ & $0.734 \pm 0.028$
& $0.710 \pm 0.010$ & $0.726 \pm 0.015$ \\
CLIP & Linear SVM
& $0.741 \pm 0.015$ & $0.747 \pm 0.016$
& $0.701 \pm 0.017$ & $0.721 \pm 0.017$
& $0.709 \pm 0.017$ & $0.719 \pm 0.019$ \\
CLIP & MLP
& $0.755 \pm 0.014$ & $0.749 \pm 0.010$
& $0.758 \pm 0.017$ & $0.738 \pm 0.022$
& $0.771 \pm 0.019$ & $0.763 \pm 0.023$ \\
\midrule
DINOv2 & LogReg
& $0.661 \pm 0.012$ & $0.667 \pm 0.010$
& $0.672 \pm 0.020$ & $0.690 \pm 0.018$
& $0.688 \pm 0.021$ & $0.697 \pm 0.017$ \\
DINOv2 & Linear SVM
& $0.658 \pm 0.011$ & $0.661 \pm 0.009$
& $0.642 \pm 0.014$ & $0.662 \pm 0.011$
& $0.679 \pm 0.020$ & $0.691 \pm 0.018$ \\
DINOv2 & MLP
& $0.726 \pm 0.018$ & $0.720 \pm 0.021$
& $0.746 \pm 0.019$ & $0.725 \pm 0.020$
& $0.747 \pm 0.018$ & $0.731 \pm 0.019$ \\
\midrule
Places365 & LogReg
& $0.642 \pm 0.009$ & $0.645 \pm 0.010$
& $0.605 \pm 0.023$ & $0.621 \pm 0.027$
& $0.562 \pm 0.013$ & $0.567 \pm 0.017$ \\
Places365 & Linear SVM
& $0.633 \pm 0.018$ & $0.634 \pm 0.018$
& $0.579 \pm 0.031$ & $0.586 \pm 0.035$
& $0.533 \pm 0.018$ & $0.533 \pm 0.021$ \\
Places365 & MLP
& $0.661 \pm 0.026$ & $0.658 \pm 0.024$
& $0.627 \pm 0.016$ & $0.595 \pm 0.017$
& $0.616 \pm 0.018$ & $0.601 \pm 0.015$ \\
\bottomrule
\end{tabular}
\captionof{table}{Additional frozen-representation classification results using the macro F1 and balanced accuracy. Values are mean $\pm$ standard deviation over 5-fold cross-validation.}
\label{tab:appendix_frozen_additional}
\end{center}

\vspace{0.8em}

\begin{center}
\small
\setlength{\tabcolsep}{4pt}
\renewcommand{\arraystretch}{1.1}
\begin{tabular}{lcccccc}
\toprule
& \multicolumn{2}{c}{\textbf{Identifiability}}
& \multicolumn{2}{c}{\textbf{Location}}
& \multicolumn{2}{c}{\textbf{Activity}} \\
\cmidrule(lr){2-3}
\cmidrule(lr){4-5}
\cmidrule(lr){6-7}
\textbf{Model}
& \textbf{F1} & \textbf{Bal. Acc.}
& \textbf{F1} & \textbf{Bal. Acc.}
& \textbf{F1} & \textbf{Bal. Acc.} \\
\midrule
CLIP FT
& $0.810 \pm 0.011$ & $0.819 \pm 0.019$
& $0.763 \pm 0.020$ & $0.747 \pm 0.035$
& $0.783 \pm 0.013$ & $0.784 \pm 0.014$ \\
DenseNet-121 FT
& $0.718 \pm 0.023$ & $0.734 \pm 0.028$
& $0.596 \pm 0.017$ & $0.645 \pm 0.029$
& $0.600 \pm 0.026$ & $0.608 \pm 0.030$ \\
EfficientNet-B0 FT
& $0.700 \pm 0.016$ & $0.715 \pm 0.015$
& $0.536 \pm 0.011$ & $0.632 \pm 0.011$
& $0.573 \pm 0.011$ & $0.603 \pm 0.007$ \\
\bottomrule
\end{tabular}
\captionof{table}{Additional full fine-tuning results using macro F1 and balanced accuracies. Values are mean $\pm$ standard deviation over 5-fold cross-validation. FT denotes full fine-tuning.}
\label{tab:appendix_finetune_additional}
\end{center}

\section{Implementation Details}
\label{app:implementation_details}

This section documents the hyperparameters, preprocessing, and cross-validation protocol used across all model evaluations to support the full reproducibility of the results reported in the main paper and Appendix~\ref{app:additional_model_results}.

\subsection{Full Fine-Tuning Configuration}
\label{app:finetune_hyperparams}

Table~\ref{tab:finetune_hyperparams} summarizes the training configuration used for CLIP ViT-B/16, DenseNet-121, and EfficientNet-B0. All three architectures were trained with a common protocol, differing only in the pretrained backbone, to support a fair comparison across the representation families.

\begin{table}[h!]
\centering
\small
\setlength{\tabcolsep}{6pt}
\renewcommand{\arraystretch}{1.15}
\begin{tabular}{p{4cm} p{9.5cm}}
\toprule
\textbf{Hyperparameter} & \textbf{Details (shared across all three models)} \\
\midrule
Backbone learning rate & $1 \times 10^{-5}$ \\
Classification head learning rate & $1 \times 10^{-4}$ \\
Weight decay & $1 \times 10^{-4}$ \\
Optimizer & AdamW \\
Learning rate schedule & Cosine annealing (no warmup) \\
Batch size & 32 \\
Maximum epochs & 10 \\
Early stopping patience & 3 epochs (based on validation quadratic weighted $\kappa$) \\
Data augmentation & Random horizontal flip ($p=0.5$) \\
Class weighting & Weighted cross-entropy loss (per-fold class weights via scikit-learn's \texttt{compute\_class\_weight(class\_weight='balanced')}) \\
Pretrained weights & CLIP: \texttt{openai/clip-vit-base-patch16}; DenseNet-121 and EfficientNet-B0: ImageNet-1K \\
Random seed & 42 \\
Cross-validation protocol & 5-fold \texttt{StratifiedGroupKFold}, with fold assignment constrained so that duplicate images detected from identical CLIP embeddings are placed in the same fold, preventing train--test leakage from duplicated visual content. Within each fold, 10\% of the training-validation split is held out for early stopping and model selection, and the test fold is used only for final evaluation. \\
\bottomrule
\end{tabular}
\caption{Training configuration for full fine-tuning experiments. All three architectures share the same optimization protocol, augmentation strategy, and class-weighting procedure; only the pretrained backbone differs.}
\label{tab:finetune_hyperparams}
\end{table}

We use a smaller learning rate for the pretrained backbone than for the randomly initialized classification head, which reduces the risk of disrupting previously learned representations while still allowing task-specific adaptation. We did not perform architecture-specific hyperparameter optimization; instead, we used a standardized configuration across the models to enable a controlled comparison. Data augmentation was limited to horizontal flipping, which preserves privacy-relevant semantics, such as identifiability, depicted location, and activity, under a simple architecture-agnostic transformation. Because the location and activity sensitivity labels are right-skewed (72.1\% and 58.1\% of the images are labeled 0, respectively), we apply class-balanced weighting to the training loss to prevent the majority class from dominating the optimization.

\subsection{Frozen-Representation Classifier Configuration}
\label{app:frozen_hyperparams}

Table~\ref{tab:frozen_hyperparams} lists the classifier hyperparameters used for the frozen representation experiments (CLIP, DINOv2, and Places365 embeddings). All classifiers were evaluated using the same 5-fold \texttt{StratifiedGroupKFold}, with the fold assignment constrained such that duplicate images detected from identical CLIP embeddings are placed in the same fold, preventing train--test leakage from duplicated visual content. We use exact-match detection rather than similarity thresholds; we verified that near-duplicate pairs (cosine similarity $\geq 0.98$ between distinct embeddings) account for only 0.24\% of the dataset, indicating negligible residual leakage.

\begin{table}[h!]
\centering
\small
\setlength{\tabcolsep}{6pt}
\renewcommand{\arraystretch}{1.15}
\begin{tabular}{p{2.5cm} p{11cm}}
\toprule
\textbf{Classifier} & \textbf{Configuration} \\
\midrule
Logistic Regression & \texttt{max\_iter=3000}, \texttt{class\_weight=balanced}, standardized input features \\
Linear SVM & \texttt{max\_iter=2000}, \texttt{class\_weight=balanced}, \texttt{dual=False}, standardized input features \\
MLP & Single hidden layer with 256 units, ReLU activation, Adam solver, $\ell_2$ penalty $\alpha=1\times10^{-4}$, batch size 64, initial learning rate $1\times10^{-3}$, maximum 200 iterations, early stopping enabled (validation fraction 0.1, 10 iterations without improvement) \\
\bottomrule
\end{tabular}
\caption{Classifier configurations for the frozen-representation experiments. All classifiers use scikit-learn default settings except where noted.}
\label{tab:frozen_hyperparams}
\end{table}

The MLP classifier uses a shallow architecture to evaluate whether nonlinear decision boundaries can improve the prediction from frozen representations while avoiding excessive task-specific adaptation. Class balancing was also applied to logistic regression and linear SVM classifiers to address the same imbalanced label distributions; the MLP classifier is omitted from this setting because scikit-learn's \texttt{MLPClassifier} does not support per-class loss weighting.

\subsection{Image Preprocessing}
\label{app:preprocessing}

Each pretrained representation used its own standard preprocessing recipe, consistent with its original training procedure rather than a single shared pipeline.

\begin{itemize}
    \item \textbf{CLIP}: Resize and center-crop to $224\times224$ with bicubic interpolation, normalized using CLIP-specific channel statistics.
    \item \textbf{DINOv2}: Resize to $256\times256$ (bicubic interpolation) followed by a $224\times224$ center crop, normalized using standard ImageNet channel statistics.
    \item \textbf{Places365}: Resize to $256\times256$ (bilinear interpolation) followed by a $224\times224$ center crop, normalized using standard ImageNet channel statistics.
\end{itemize}

Each representation's native preprocessing pipeline was retained rather than standardized, because forcing a shared pipeline (e.g., applying CLIP-specific normalization to DINOv2) would introduce an input distribution mismatch relative to each model's pretraining setup, degrading representation quality and undermining the frozen-representation comparison. All embeddings were L2-normalized before classification.

\subsection{Computing Infrastructure}
All experiments were performed on a single NVIDIA RTX 4090 GPU. The software environment used Python 3.11, PyTorch 2.10.0 with CUDA 12.8, TorchVision 0.25.0, Transformers 5.6.2, and Scikit-learn 1.8.0.

\end{document}